\documentclass{article}

\usepackage{arxiv}

\usepackage[utf8]{inputenc} 
\usepackage[T1]{fontenc}    
\usepackage{hyperref}       
\usepackage{url}            
\usepackage{booktabs}       
\usepackage{amsmath}
\usepackage{amsfonts}       
\usepackage{nicefrac}       
\usepackage{microtype}      
\usepackage{graphicx}
\usepackage[numbers,sort&compress]{natbib}
\usepackage{doi}
\usepackage{acronym}
\usepackage{csquotes}
\usepackage{subcaption}

\acrodef{DER}[DER]{Distributed Energy Resources}
\acrodef{LLM}[LLM]{Large Language Model}
\acrodef{OPF}[OPF]{Optimal Power Flow}
\acrodef{LV}[LV]{low-voltage}
\acrodef{p.u.}[p.u.]{per unit}
\acrodef{AC}[AC]{alternating current}
\acrodef{CoT}[CoT]{Chain of Thought}
\acrodef{ART}[ART]{Automatic Multi-step Reasoning and Tool-use}

\title{Power Grid Representation for Large Language Models: A Case Study on Voltage Control\thanks{Most of this work was conducted from October to November 2025.}}

\author{Juliane Meyer zu Köcker\thanks{Both authors contributed equally to this research.} \\
	Carl von Ossietzky Universität Oldenburg\\
	Oldenburg, Germany \\
	\And
	Jonas Augustin\footnotemark[2] \\
	Carl von Ossietzky Universität Oldenburg\\
	Oldenburg, Germany \\
	\AND
	\href{https://orcid.org/0000-0001-5339-6553}{\includegraphics[scale=0.06]{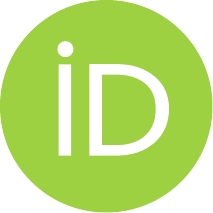}\hspace{1mm}Rico Schrage} \\
	Carl von Ossietzky Universität Oldenburg\\
	OFFIS - Institute for Information Technology\\
	Oldenburg, Germany \\
	\And
	\href{https://orcid.org/0000-0003-1881-9172}{\includegraphics[scale=0.06]{orcid.pdf}\hspace{1mm}Astrid Nieße} \\
	Carl von Ossietzky Universität Oldenburg\\
	OFFIS - Institute for Information Technology\\
	Oldenburg, Germany \\
}

\renewcommand{\shorttitle}{Power Grid Representation for LLMs}

\hypersetup{
pdftitle={Power Grid Representation for Large Language Models: A Case Study on Voltage Control},
pdfauthor={Juliane Meyer zu Köcker, Jonas Augustin, Rico Schrage, Astrid Nieße},
pdfkeywords={Energy, Power grid optimization, Agents, Large language models, Data structure, Reasoning},
}

\begin{document}
\maketitle

\begin{abstract}
Power system operation requires handling complex physical constraints and responding to unexpected events, where optimization-based tools may not always provide practical guidance. Large language models (LLMs) offer a new way to reason about such situations using natural-language descriptions of system states. In this paper, we explore different ways to represent power grid data (measurements and topology) as a basis for solving an operational task, here voltage control, using LLMs. We compare the results with a baseline solution obtained with a conventional optimal power flow solver. In our study, we include two differently sized power grids, seven data representation choices, and two large language models. Our experiments indicate that both representation format and model selection significantly affect solution quality and runtime. In particular, using JSON as the grids' structural representation consistently outperforms plain text. 
\end{abstract}

\keywords{Energy \and Power grid optimization \and Agents \and Large language models \and Data structure \and Reasoning}

\section{Introduction}
Power system operation requires continuous reasoning under varying situations, including uncertainty and incomplete information \cite{Cheng2025,sarwar2025largelanguagemodelspower}. For operators, it is inherently non-trivial to make decisions across a variety of problems and edge cases, especially considering the decentralized nature of future distribution grids driven by the growth of various \acp{DER}. Some problems can be addressed by formulating and solving the \ac{OPF} to determine optimal setpoints and resolve operational issues. However, \ac{OPF}-based approaches require complete grid data and are typically tailored to specific problem formulations. In practice, this may limit their usefulness for ad hoc reasoning in human-in-the-loop decision-making, which is highly relevant in safety-critical systems.

\acp{LLM} offer a different paradigm for operational reasoning using natural language. In energy systems, \acp{LLM} are already widely studied across a range of topics \cite{10.1145/3679240.3734586,10.1145/3679240.3734638}, whereas, regarding their application to power system operation, the literature is rather sparse but promising. \acp{LLM} have recently demonstrated promising capabilities for solving complex problems, including in power system operation \cite{Xiang2025LLM,Cheng2025}. They can reason over incomplete or partially structured inputs and are flexible across a wide range of tasks due to the large datasets they are trained on. As a further advantage, \acp{LLM} can also interact with the user and directly provide human-readable explanations for their recommendations. Following the paradigm shift to decentralization in information representation and control, this would also be a fit for an autonomous cognitive agent that observes its environment and solves problems based on provided objectives (e.g., cost minimization or maintaining a certain level of comfort). 

A crucial part of applying language models to energy systems is the design of the prompt, particularly how the data is represented and structured \cite{Xiang2025LLM,chen2025prompt}. In a power grid, there are two types of data whose representations may matter: first, topological data and component parameters; and second, measurement data. This paper will focus on evaluating different data representations and their availability, laying a foundation for applying \acp{LLM} reasoning to power grid problems. As an exemplary power grid problem, we choose voltage control due to its prevalence and local nature. We evaluate seven representation choices across two grids using two open-source large language models (gpt-oss-20b / 120b).

In this paper, we show, using these exemplary setups, that \acp{LLM} can solve the given voltage control problems with reasonable reliability while having only access to simple, non-algorithmic tools. Further, we show that the representation choices can affect solution quality and reasoning runtime. 

Therefore, the contributions of this paper are the following:
\begin{enumerate}
    \item A first study of how input data representation affects LLM-based reasoning in power system operation.
    \item A comparison of seven representation combinations and their impact on solution quality and runtime.
    \item An exemplary evaluation of LLM-based voltage control against a conventional AC-\ac{OPF} baseline.
\end{enumerate}
\section{Related Work}
\acp{LLM} are known to perform well on natural language processing tasks. The utilization of \ac{LLM} capabilities for reasoning necessitates a rapid review of existing methods and techniques. However, to the best of our knowledge, there is no prior work that investigates how input data representations affect \ac{LLM}-based reasoning in power system operation. As a result, our approach builds on foundational, non-energy research regarding prompt design and structured data representations. In the following, we first review this foundational literature and then summarize existing energy-specific applications of \acp{LLM} to power grid operation.

\paragraph{Prompt engineering \& Data representation}
To get an \ac{LLM} to follow your instructions precisely, you need to create a fitting prompt. By introducing \ac{CoT} \cite{wei_chain--thought_2023} and, subsequently, automatic \ac{CoT} \cite{zhang_automatic_2022}, reasoning-oriented prompting interventions are introduced into the prompting process. Guiding the model to reason by self-generated intermediate steps (e.g., structured decompositions) improves its performance on arithmetic, common-sense, and symbolic-reasoning benchmarks, demonstrating its ability to solve more complex tasks. To further improve reasoning, automatic \ac{CoT} can be extended using the \ac{ART} framework \cite{paranjape_art_2023}. \ac{ART} integrates tool use into multi-step reasoning by selecting and setting up tool calls, such as code execution, further improving performance relative to \ac{CoT}.

Structured data, such as information about a power grid, must be converted into a sequence of tokens to feed it into an \ac{LLM}. In \enquote{Talk Like a Graph} \cite{fatemi2023talklikegraphencoding}, the authors investigate different representations of graph-structured data. The formalized transformation of graph components (nodes and edges) into structured natural-language sequences demonstrates that variations in representation affect \ac{LLM} performance on graph reasoning tasks. In \enquote{Table Meets LLM} \cite{sui_table_2024}, different representations of structured data and their impact on \ac{LLM} reasoning performance are compared. Results show that the type of input structure matters. A recent paper addressed the more complex problem of summarizing and analyzing large amounts of data \cite{sundararajan_input_2025}. The results show differences between input data represented as text and in JSON format.

\paragraph{Grid control with LLMs}
The use of \acp{LLM} for power system dispatch operations has been examined and shows potential for improvement \cite{Xiang2025LLM}. Using a general-purpose \ac{LLM} with domain-specific prompt engineering allows the evaluation of dispatch guidelines and grid state and thereby enables secure decision-making. \enquote{GAIA} \cite{Cheng2025}, a fine-tuned \ac{LLM} for dispatch recommendations, is a further step in this field of application. Both papers focus on assisting human operators during their work, whereas \enquote{Grid-Agent} \cite{zhang_grid-agent_2025} proposes a multi-agent framework that includes \ac{LLM}-based reasoning for real-time power grid control. This framework does not depend solely on \acp{LLM} but also includes numerical solvers and interfaces to grid simulation and operators. The results in these papers show that \acp{LLM} can understand and reason about power grid problems when integrated with energy grid-related information spaces and tools. This extends their applicability beyond natural language processing tasks to control problems as well.
\section{Methodology} 

This section presents the model for the exemplary voltage control problem, selected for its representative role in power grid management and thereby for its practical and yet comprehensible nature. The subsequent introduction presents the methodological framework for prompts and tool chains, before defining the central contribution: the structured representation of input data supplied to the model.

\subsection{Modeling voltage control}
For voltage control, it is necessary to model the power grid. A grid consists of buses, lines, and devices (generators and loads). Every device can be directly regulated by the central \ac{LLM} controller.

For the grid simulations, we use the well-known steady-state \ac{AC} power flow equations, given in the appendix \ref{sec:PowerFlowEqu}, implemented in Pandapower \cite{Thurner2018Pandapower}.

The voltage-control problem consists of two parts. First, the magnitude of the voltages (in \ac{p.u.}) on every bus must meet the range [0.9, 1.1] \ac{p.u.}. Second, the objective states that the downregulation of generators and load-shedding must be minimized. 

\subsection{Prompt design} 
To enable the LLM-based controller to regulate the grid, a system-control-prompt combination (hereafter, the prompt) is defined. The system prompt starts the \ac{LLM} and focuses on the control objective, while the control prompt initiates the control process and provides the grid topology and measurement data. Firstly, an initial prompt structure (prompt design) is defined, upon which the alternative input representations are evaluated by replacing only that structure while maintaining the prompt formulation unchanged. The control task is described structurally, with an examination of the objective, available tools and their effects, and operational rules, such as ending regulation only when all bus voltages lie within bounds. By including reasoning frameworks like \ac{CoT} \cite{zhang_automatic_2022, wei_chain--thought_2023} and \ac{ART} \cite{paranjape_art_2023}, the \ac{LLM} is guided during the regulation process and encouraged to use tools in a stepwise control loop. 

The four available tools are described by providing the expected tool call, the required input parameters, and a description: (1) request the updated measurements for the whole grid, (2/3) adjust a generator/load, and (4) end the process when all voltages are within the defined bounds.

According to \cite{chen2023mapo}, the \acp{LLM}' task understanding improves by adapting the prompt to the model it is used on. In order to generate model-specific prompts, each model (gpt‑oss‑20b and gpt‑oss‑120b \cite{openai_gpt-oss-120b_2025}) is instructed to reformulate and optimize the initial prompt, yielding model‑specific prompts that enhance clarity and precision. 

The final prompt design is validated on a 5-bus power grid with two branches, with one device per node except the grid connection bus. The test scenarios encompass one lower, none, or one upper voltage violation.
Following the test method of \cite{barrie2025promptstabilityscoringtext} for the intra-prompt-stability analysis, each prompt is run for 30 iterations. In our pre-study, 10 iterations are run per scenario (one lower violation, nominal, one upper violation). The formulation, topology, and measurement representation remain unchanged across iterations. Thereby, the prompt is tested for its behavior with upper and lower voltage violations as well as in a balanced grid. 
The performance measure is the average success rate over 30 iterations, which is determined by the \acp{LLM} ability to call the regulated function and recognize a valid system state. A system state is valid when all voltages fall within the specified range of [0.9, 1.1] \ac{p.u.}. The minimum success rate for this 5-bus test is set to at least 25/30 which is exceeded by the final prompts for each \ac{LLM} and the different input representations presented in the following chapter. The prompts are chosen for the further study and remain unchanged during the evaluation of the input representation.

\subsection{Input representation} \label{sec:Input_rep}
The prompt encodes two sets of grid-specific data: a description of the grid topology, which specifies the connections of devices to buses and the inter-bus lines, and a set of measurement data, which includes bus voltages, load demands, and generator infeeds. The following three input-representation variants are evaluated. 

Firstly, the JSON inputs are translated into a natural-language graph description, as proposed by \cite{fatemi2023talklikegraphencoding}, to test whether a textual encoding improves the model's structural understanding. Secondly, the integration of topology and measurement data is achieved by aligning each node's measurements with its topological entry, thereby reducing the distance between related data and enabling more targeted adjustments. Thirdly, a feedback radius is introduced, expanding tool feedback beyond the actuation node to include measurements from neighboring nodes at one or three hops. This allows evaluating whether the local context improves source identification or instead overloads the model, enabling the process to continue with the provided feedback via iterative tool calling.

\subsection{Iterative tool calling}
The control prompt initiates an iterative tool calling process, as introduced by \cite{paranjape_art_2023}, called \ac{ART}. The \ac{LLM} processes the prompt, selects a tool, and executes a tool call. Each tool, except the final tool, is designed to return feedback, which is then fed into the \ac{LLM} to initiate the next stage of reasoning and to select the subsequent tool. This cycle of tool–feedback–reasoning is intended to run autonomously until the final tool is called. The control prompt is utilized only once to initiate the process. Thereafter, the \ac{LLM} proceeds based on tool feedback until it concludes that all voltages lie within the acceptable band. At this point, the \ac{LLM} calls the designated final tool to indicate all measurements are in bounds and to signal termination of the regulation loop.

\section{Evaluation setup} 
\begin{figure}[htb]
    \centering
    \begin{subfigure}{0.32\linewidth}
        \centering
        \includegraphics[width=\linewidth]{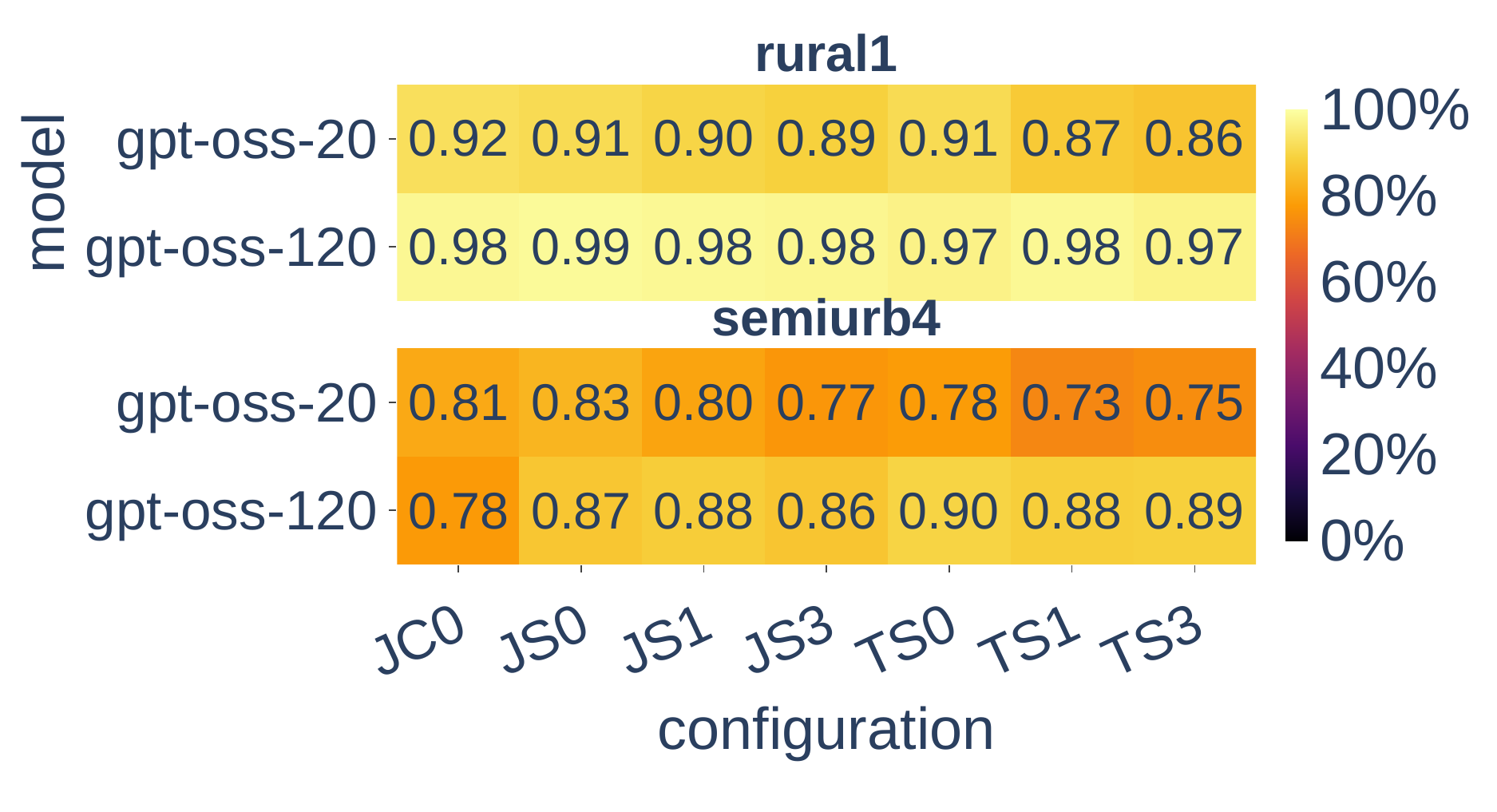}
        \subcaption{Success rate heatmap}
        \label{fig:success-rate-heatmap}
    \end{subfigure}
    \begin{subfigure}{0.32\linewidth}
        \centering
        \includegraphics[width=\linewidth]{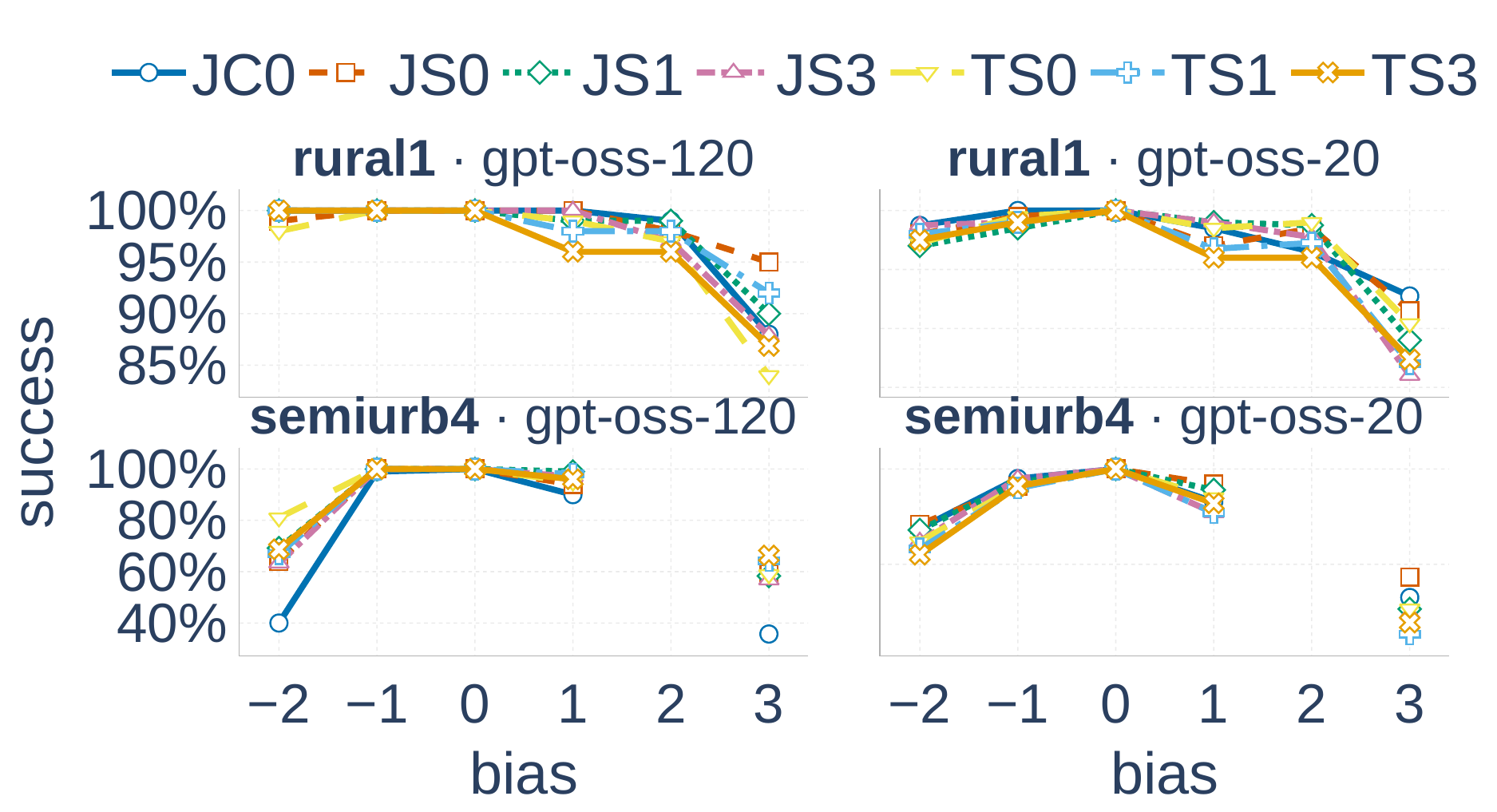}
        \subcaption{Success rate over bias per grid and model}
        \label{fig:bias-robustness}
    \end{subfigure}
    \begin{subfigure}{0.32\linewidth}
        \centering
        \includegraphics[width=\linewidth]{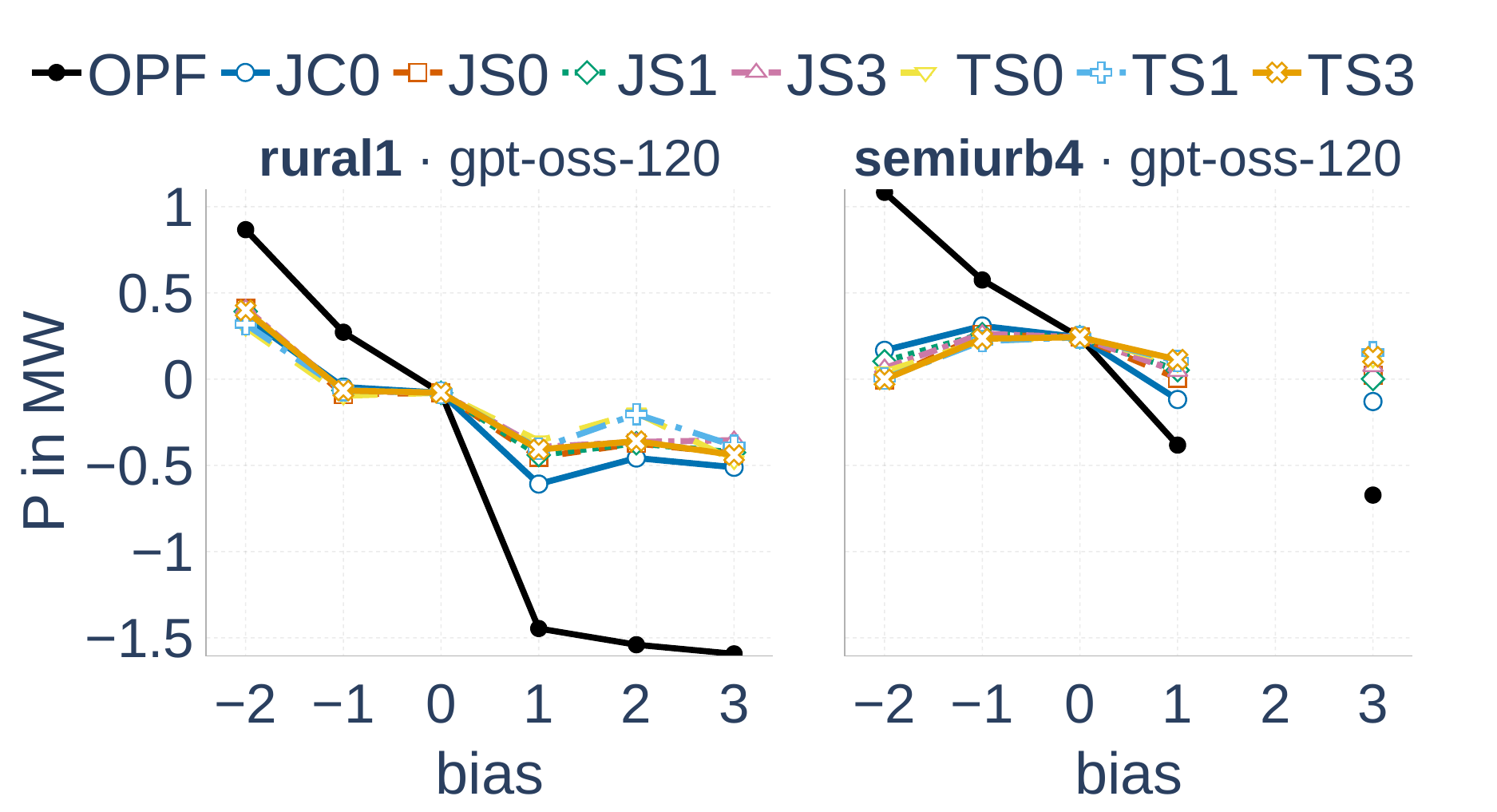}
        \subcaption{Slack power over bias per grid and model}
        \label{fig:bias-robustness-slack}
    \end{subfigure}
    \begin{subfigure}{0.32\linewidth}
        \centering
        \includegraphics[width=\linewidth]{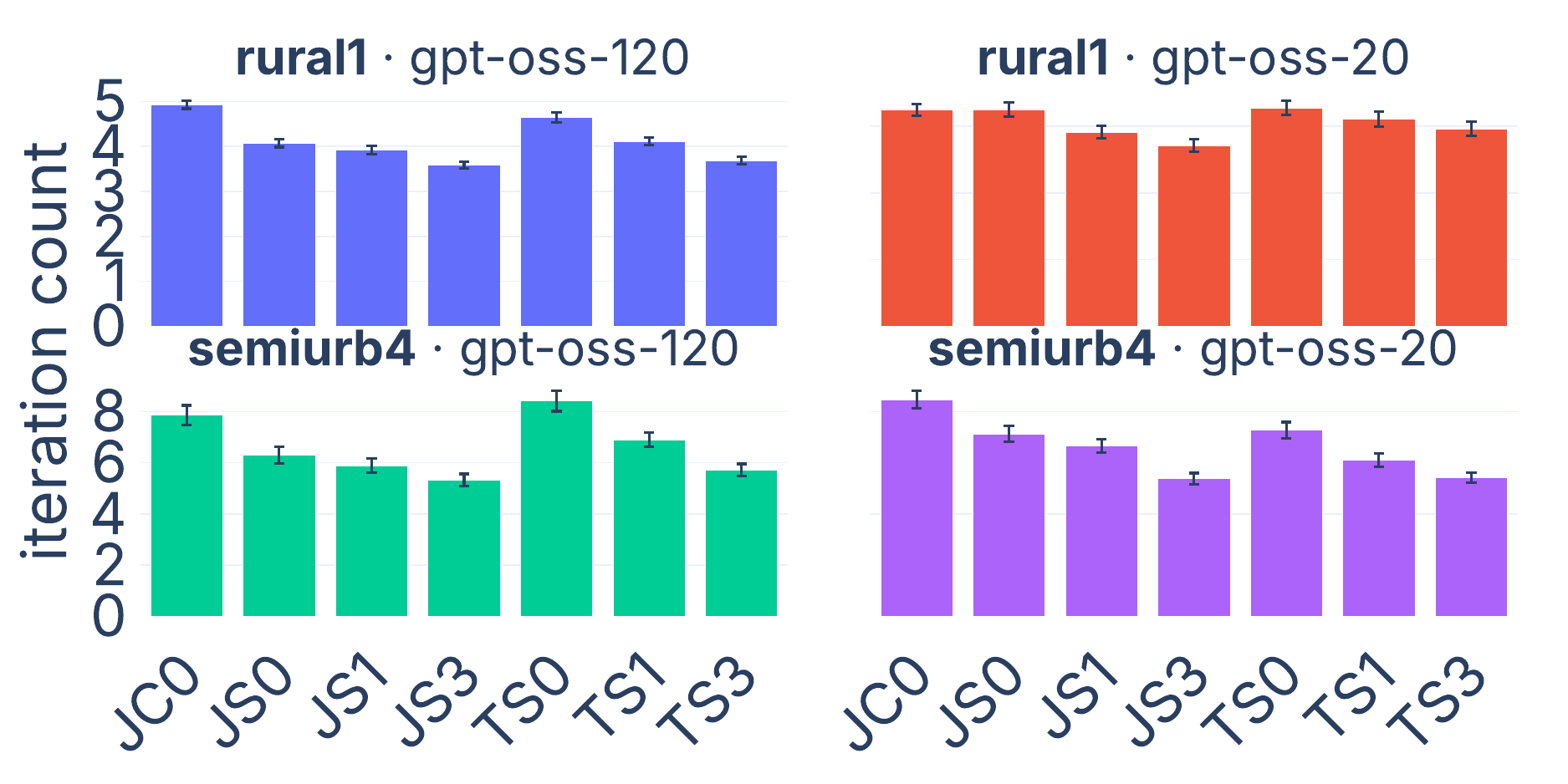}
        \subcaption{Iteration count per configuration}
        \label{fig:tool-count-bar}
    \end{subfigure}
    \begin{subfigure}{0.32\linewidth}
        \centering
        \includegraphics[width=\linewidth]{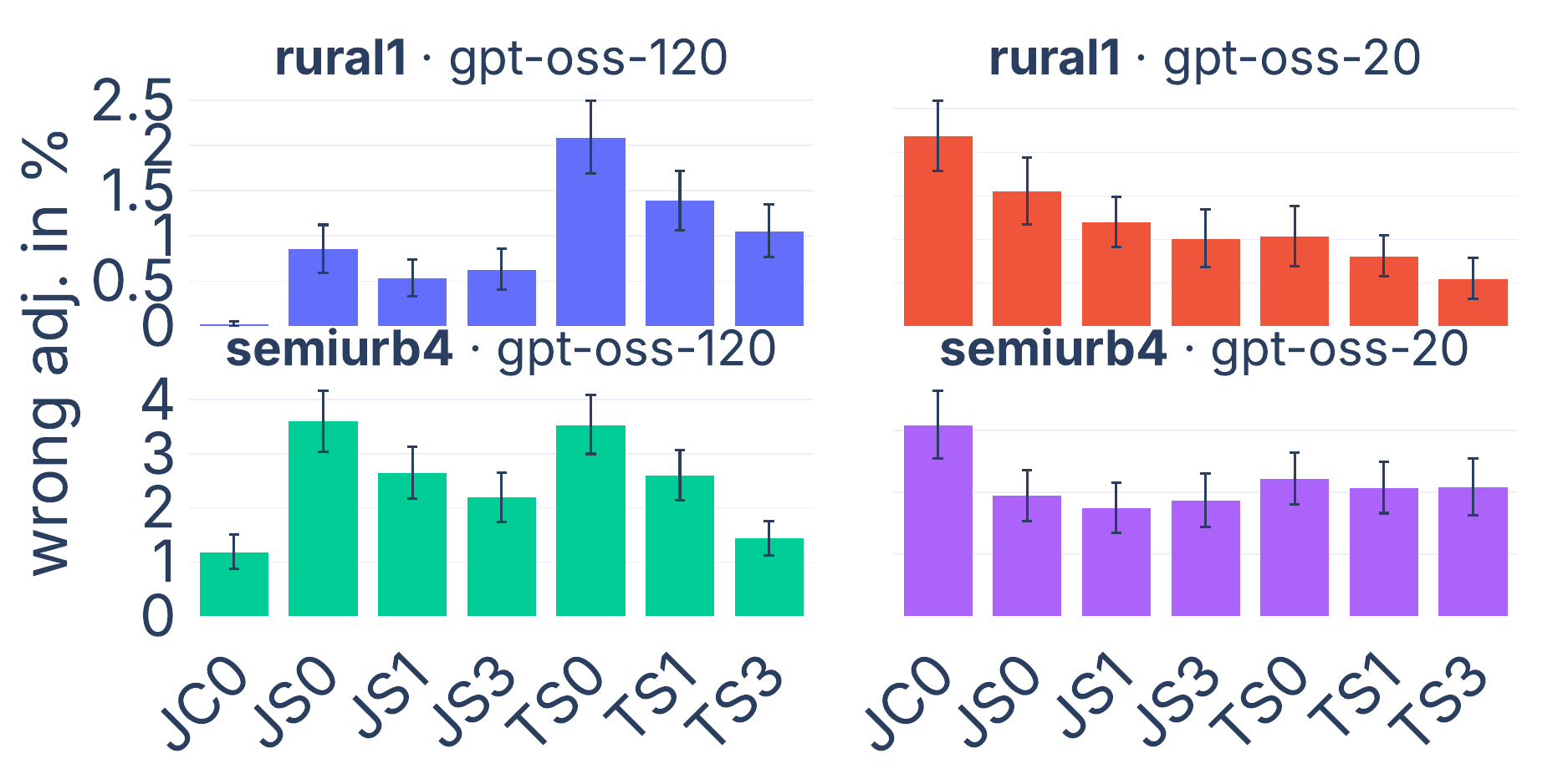}
        \subcaption{Wrong adjustments in \%}
        \label{fig:wrong-adj-bar}
    \end{subfigure}
    \begin{subfigure}{0.32\linewidth}
        \centering
        \includegraphics[width=\linewidth]{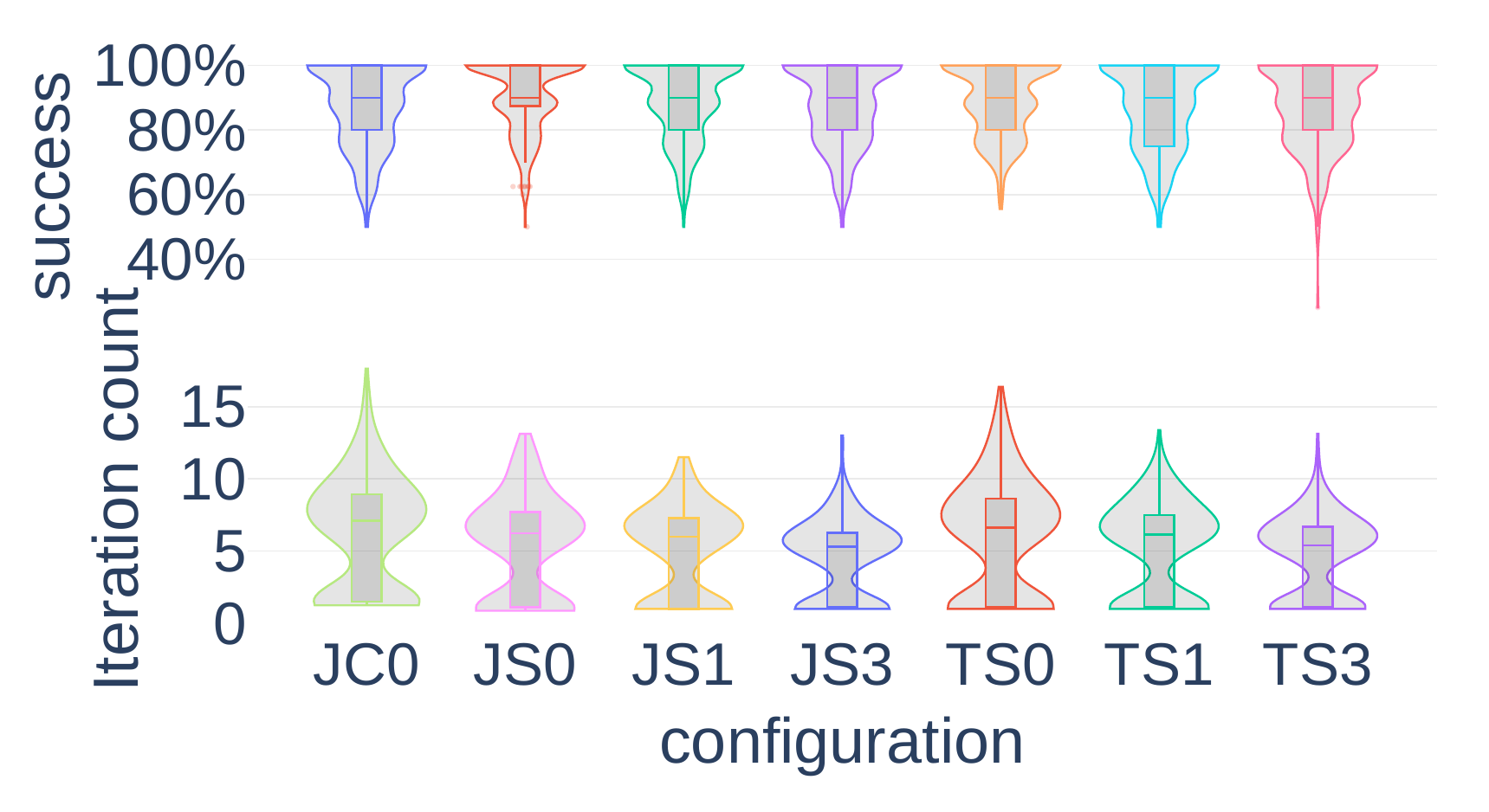}
        \subcaption{Robustness: Success rate and Iteration count}
        \label{fig:iteration-violing}
    \end{subfigure}
    \caption{Feature comparisons over success, slack power and iteration count}
    \label{fig:main-figure}
\end{figure}
The study uses two \ac{LV} star-topology grids from the SimBench dataset \cite{Meinecke2020Simbench, Spalthoff2019SimBench} modeled in Pandapower \cite{Thurner2018Pandapower}, a \textit{rural1} grid characterized by a relatively low number of nodes and a high number of generators (\texttt{1-LV-rural1{-}{-}0-no\_sw}), and a \textit{semiurb4} grid with a larger number of nodes and only one generator (\texttt{1-LV-semiurb4{-}{-}0-no\_sw}). Voltage violations are introduced in both grids by adjusting generators or loads, thereby creating node malpositions. 
Different scenarios are defined with either none (bias: 0), one (bias: -1/1), or two (bias: -2/2) devices causing lower/upper voltage violations. Additionally, a scenario with two devices causing upper and lower voltage violations (bias: 3) is defined. All biases are applied to both grids, except for bias 2, which cannot be applied to the \textit{semiurb4} grid because it contains only a single controllable generator. 

Runs consist of three primary scenarios: lower violations, no violations, and upper violations. However, the mixed-direction cases (bias = 3) are examined separately, and the \textit{semiurb4} grid lacks a bias -2 scenario. Each scenario is executed 100 times, resulting in 300 iterations per run.

With the three different input data variations described in \autoref{sec:Input_rep}, the seven data representation setups described in \autoref{tab:Input_rep_scenarios} are created for the evaluation. The scenarios are already presorted based on intermediate results. 
\begin{table}[h]
\centering
\caption{Input representation setups. Each setup is coded by a short form of the combination (e.g., JS0 = JSON, separate topology and measurements, feedback only from adjusted node (0-hop radius)).}
\begin{tabular}{cccl}\toprule
 \textbf{Setup} & \textbf{Format} & \textbf{Input data} & \textbf{Tool feedback}  \\
\midrule
\textbf{JS0}  & JSON & separated &  adjustment node\\
\textbf{TS0}  & Text & separated &  adjustment node\\
\textbf{JC0}  & JSON & combined  &  adjustment node\\
\textbf{JS1}  & JSON & separated &  one hop radius\\
\textbf{JS3}  & JSON & separated &  three hops radius\\
\textbf{TS1}  & Text & separated &  one hop radius\\
\textbf{TS3}  & Text & separated &  three hops radius\\
\bottomrule
\end{tabular}\label{tab:Input_rep_scenarios}
\end{table}
By combining each data representation setup from table \autoref{tab:Input_rep_scenarios} with the four grid-scenario runs, the resulting scenarios emerge.  

The evaluation of results is based on different performance metrics: the success rate of iterations, the power at the slack node, the number of iterations required to regulate the grid within bounds, and the number of incorrect adjustments.
The success rate is defined as the ratio of runs in which the final tool is called, and all voltage measurements lie within the acceptable bounds. Consequently, a high success rate is considered a principal objective.

The slack bus power represents the active and reactive power required to balance the system (positive = power generation). It is used as a measure to evaluate the efficiency of the \ac{LLM}s' action. The slack bus power is set into context by solving an equivalent \ac{OPF} as baseline.

The number of iterations required until the final tool is called is used to evaluate the \acp{LLM} comprehension of the grid. The enhanced efficiency, characterized by fewer iterations, suggests that the \ac{LLM} has achieved a more accurate model of grid dynamics and topology. This enhanced understanding enables more rapid and effective responses to voltage violations. Consequently, a lower iteration count is desired.

The number of wrong adjustments refers to the adjustments that move the voltage measurements away from the acceptable band. The metric is also evaluated as a ratio of wrong adjustments to the total iteration count.

\section{Results}
\autoref{fig:success-rate-heatmap} and \autoref{fig:bias-robustness} show that a high absolute bias corresponds to a lower success rate. Bias 3, in particular, shows a low success rate, presumably due to the problem's higher complexity. The larger \textit{semiurb4} grid also has lower success rates, indicating that larger grids make reasoning more difficult and lead to more failures. The gpt‑oss‑120b, with more active parameters, has a higher success rate, suggesting that a larger model is better at solving the problem. Different configurations seem to have only a marginal effect on the success rate. Furthermore, \autoref{fig:iteration-violing} demonstrates that all configuration success rates and iteration counts are robust with some outliers. 

\autoref{fig:bias-robustness-slack} shows the comparison of the average slack power for different configurations against the \ac{OPF} results and reveals overregulation by the \ac{LLM} for all setups. The \ac{OPF} uses minimal regulation of loads and generators to bring the grid back within bounds. The \ac{LLM} regulation results in lower absolute power flow at the slack node, indicating more regulation than strictly necessary to return the grid to bounds.

When comparing different configurations in \autoref{fig:tool-count-bar}, the JSON representation results in a slightly lower iteration count than the text representation when the two remaining aspects are the same. This is evident across all grids and models. A shorter iteration count indicates a faster solution, resulting from a better understanding of the problem. Since JSON encoding is shorter, it uses less space in the context window, thereby increasing the amount of available information on previous adjustments. Additionally, much of the training data for \acp{LLM} is in JSON format, which may explain lower iteration counts. In contrast to the iteration count, the wrong adjustment rate, shown in \autoref{fig:wrong-adj-bar}, is dependent on the data format in combination with the \ac{LLM}. The larger model regulating the \textit{rural1} grid shows a lower rate of wrong adjustments while other configurations show either a higher or similar rate of wrong adjustments when the JSON-format is used. 

When combining the grid structure with the measured values, as visible in \autoref{fig:tool-count-bar}, the overall iteration count is among the highest. More importantly, the percentage of incorrect adjustments presented in \autoref{fig:wrong-adj-bar} decreases for the larger model and increases for the smaller model. This suggests that the small \ac{LLM} struggles to find the correct adjustments based on one large data set instead of two separate ones. Contrarily, the large model with more active parameters yields a considerably lower ratio of erroneous adjustments, suggesting that the combination is profitable when the large data set can be handled.

Configurations with a feedback radius reduce the iteration count, as shown in \autoref{fig:tool-count-bar}, and thereby reach a solution faster. This is presumably due to the get-measurements tool being called less often, since the information about changes is already provided. By providing feedback, the share of wrong adjustments, shown in \autoref{fig:wrong-adj-bar}, decreases for the large \ac{LLM}. However, the results for the small model are less conclusive. When controlling the \textit{rural1} grid, feedback reduces the number of incorrect adjustments, whereas no clear effect is observed when controlling the \textit{semiurb4} grid. This suggests that feedback helps larger models to reason more effectively, while smaller models may struggle with the increased input complexity of larger grids.

\section{Conclusion and Future Work}
We demonstrated that \acp{LLM} can reliably perform voltage control tasks when provided with well‑structured data. Across seven input formats and two LV grids, two \acp{LLM} show reduced success in adjusting the grid as the number of voltage violations increases. The larger gpt-oss-120b model had a better success rate than the smaller gpt-oss-20b model, but still over-regulates devices compared to an \ac{OPF}. JSON‑encoded topology and measurements yielded fewer iterations than plain text, while including a feedback radius further reduced the count. It is demonstrated that the type of representation influences the quality of the solution, whereas the success is more dependent on the grid and the model.

For future work, a focus point could be to extend the study with multiple \acp{LLM}, especially multiple \acp{LLM} with a similar number of active parameters. Furthermore, an in-depth understanding of the grid could be evaluated by testing the \acp{LLM} on multiple grid control tasks, such as line loading or reactive power control, or by using meshed grids. To achieve a more accurate grid actuator model, a multi-agent system could be used to simulate grid control with decentralized execution and device- or node-specific limitations. 

\section*{Acknowledgments}
We thank Andreas Peter (SSI, Carl von Ossietzky Universität Oldenburg) for providing the computing infrastructure used in our experiments. We also thank Marvin Büchel (SSI, Carl von Ossietzky Universität Oldenburg) for his dedicated support in ensuring the continuous operation of our experimental setup on the servers.


\appendix

\section{Data availability}\label{sec:DataAvailability}
The code for this study is available on: \url{https://github.com/Digitalized-Energy-Systems/power-grid-representation-for-large-language-models}, the result data can be found on: \url{https://doi.org/10.5281/zenodo.18419405}.

\section{Power flow equations}\label{sec:PowerFlowEqu}
The following power flow equations are originally formulated in this way in \cite{GraingerStevenson1994}.
\begin{equation}\label{equ:powerflowequP}
P_i = \sum_{n=1}^{N} \lvert Y_{in} \rvert V_i V_n 
\cos\left(\theta_{in} + \delta_n - \delta_i\right)
\end{equation} 

\begin{equation}\label{equ:powerflowQ}
Q_i = - \sum_{n=1}^{N} \lvert Y_{in} \rvert V_i V_n 
\sin\left(\theta_{in} + \delta_n - \delta_i\right)
\end{equation}
$P_i$ and $Q_i$ denote the grids real and reactive power injected at bus $i$. The voltage magnitudes at buses $i$ and $n$ are represented by $V_i$ and $V_n$, while $\delta_i$ and $\delta_n$ denote the corresponding voltage phase angles. The term $Y_{in} = |Y_{in}| \angle \theta_{in}$ is the $(i,n)$ element of the bus admittance matrix, where $|Y_{in}|$ and $\theta_{in}$ are its magnitude and phase angle. $N$ represents the total number of buses in the power system.

\end{document}